\documentclass[trackchanges,twocolumn]{aastex701}

\usepackage{multirow}
\usepackage{booktabs}

\newcommand\aastex{AAS\TeX}
\newcommand\latex{La\TeX}
\newcommand{\logg}{\log g}

\newcommand{\teff}{T_{\mathrm{eff}}}

\newcommand{\numax}{$\nu_{\mathrm{max}}$}

\newcommand{\orcidlink}[1]{\protect\href{https://orcid.org/#1}{\textsuperscript{\protect\includegraphics[width=8pt]{Figs/orcid.png}}}}

\defcitealias{Palicio_2026}{P26}

\begin{document}




\title{Simple Stellar Populations with \textit{Gaia} Data Release 4: Asteroseismic Surface Gravities and Masses for Four Million Field Stars}

\shorttitle{Simple stellar populations of field red giants from \textit{Gaia} DR4}
\shortauthors{Hon et al. }

\author[orcid=0000-0003-2400-6960,gname='Marc',sname='Hon']{Marc Hon}
\affiliation{Department of Physics, National University of Singapore, Singapore 117551, Singapore}
\email[show]{mtyhon@nus.edu.sg}  

\author[orcid=0000-0002-4879-3519,gname=Dennis,sname='Stello']{Dennis Stello} 
\affiliation{School of Physics, University of New South Wales, Sydney, NSW 2052, Australia}
\affiliation{Sydney Institute for Astronomy, School of Physics, University of Sydney, NSW 2006, Australia}
\email{d.stello@unsw.edu.au}

\author[orcid=0000-0002-6550-7377,gname=Alejandra,sname=Recio-Blanco]{Alejandra Recio-Blanco}
\affiliation{Universit\'e C\^ote d'Azur, Observatoire de la C\^ote d'Azur, CNRS, Laboratoire Lagrange, Nice, France}
\email{alejandra.recio-blanco@oca.eu}

\author[orcid=0000-0002-7432-8709]{Pedro A. Palicio}
\affiliation{Universit\'e C\^ote d'Azur, Observatoire de la C\^ote d'Azur, CNRS, Laboratoire Lagrange, Nice, France}
\affiliation{IAC - Instituto de Astrofisica de Canarias, Via Láctea s/n, 38200 La
Laguna S.C., Tenerife, Spain}
\affiliation{Department of Astrophysics, University of La Laguna, Via Láctea
s/n, 38200 La Laguna S.C., Tenerife, Spain}
\email{pedro.alonso.palicio@iac.es}

\author[orcid=0000-0001-7516-4016]{Joss Bland-Hawthorn}
\affiliation{Sydney Institute for Astronomy, School of Physics, University of Sydney, NSW 2006, Australia}
\email{jbh@physics.usyd.edu.au}

\begin{abstract}
The breadth of spectroscopic data from \textit{Gaia} Data Release 4 (DR4), when combined with the precision of fundamental parameters from emerging all-sky asteroseismic surveys, provides new exquisite detail in studying Galactic stellar populations. 
We present an improved asteroseismic calibration of surface gravities for 4,070,010 red giants in \textit{Gaia} DR4, achieving precision levels ranging from below 0.1 dex to $\sim$0.2 dex, depending on spectroscopic quality. Following calibration, the high-quality spectroscopic sample reveals distinct evolutionary features in the Kiel diagram consistent with theoretical expectations, including the red clump, the asymptotic giant branch bump, and the red giant branch bump. We further infer stellar masses from high-quality spectroscopic parameters with typical uncertainties of 15\%, allowing us to isolate stellar populations in narrow intervals of mass and metallicity. By tracking stellar overdensities within such populations, we establish empirical evolutionary landmarks that can be used as anchor points in the calibration of stellar evolutionary models.
\end{abstract}


\section{Introduction}

Red giants spend relatively long periods in a small number of regions of the Kiel diagrams. 
As a result, large stellar samples show overdensities associated with the red giant branch bump, the helium-core burning ``red clump", and the asymptotic giant branch bump (or clump).
The locations and shapes of these features depend on mass and chemical composition. They therefore provide important benchmarks to calibrate stellar evolution models and hence ultimately stellar ages
\citep{CassisiSalaris1997,ChristensenDalsgaard2015,
GirardiSalaris2001, 
Castellani1991,Bossini2015,Constantino2015,Dreau2022}. 
In addition, they are useful tracers of Galactic populations \citep[e.g.][]{Girardi1999}, and serve as standard candles for determining distances in the Galaxy and beyond 
\citep{Cannon1970,Paczynski1998,
Pulone1992,Salaris2013}.
 
The features are often most clearly identified in star clusters, whose color–magnitude diagrams represent approximately coeval (same age) populations with relatively narrow chemical compositions
\citep{Ferraro1999,Conroy2013,Nataf2013,Ferreira2025}.
Clusters therefore underpin much of modern stellar evolution theory, and hence our ability to infer stellar ages across the Universe. However, clusters are only found in a limited combination of age and chemical composition, and the most simple populations -- the open clusters -- are often not very populous. This makes it difficult to trace every stellar evolutionary feature for any mass and chemical composition one would require for robust stellar model calibrations.
Although field stars are abundant and span a more `continuous' sampling of the stellar parameter space, the main obstacle in using them as population benchmarks, based on spectroscopic observations, is surface gravity $\logg$. Spectroscopic gravities are precise enough for broad population work, but modest systematic trends or scatter can blur neighboring evolutionary sequences. Fortunately, asteroseismic surface gravities are much more precise for stars with detectable solar-like oscillations \citep{HekkerChristensenDalsgaard2017,Pinsonneault2025}. Although the number of stars with seismic data is orders of magnitude lower than what we have spectroscopic data for, they provide a strong reference set with which to calibrate spectroscopic measurements, particularly $\logg$ \citep{Pinsonneault14,Pinsonneault2025}.

The \textit{Gaia} mission \citep{GaiaMission2016} operates the Radial Velocity Spectrograph, whose data the General Stellar Parametriser from Spectroscopy (GSP-Spec, \citealt{RecioBlanco2023}) pipeline uses to infer effective temperature, surface gravity, metallicity, and chemical abundances. While \textit{Gaia} Data Release 3 (DR3) demonstrated how such data could be used to study features in the Kiel diagram
 \citep{GaiaDR3,RecioBlanco2023}, 
DR4 \citep{Gaia_DR4} has now expanded the GSP-Spec sample to about 35 million stars and provides the statistical power needed to trace much weaker structures, particularly when the surface gravity precision is improved (\citealt{Palicio_2026}, hereafter \citetalias{Palicio_2026}).

Here, we present a new calibration of the \textit{Gaia} DR4 GSP-Spec gravities of red giants to an asteroseismic scale, which in addition provides predicted stellar masses 
for over 4 million red giant stars.
We present our results with an empirical view of simple stellar populations (same mass and metallicity) in the red giant Kiel diagram. 



\section{Data selection and $\logg$ calibration}
\label{sec:data_analysis}

The parent GSP-Spec catalogue by \citetalias{Palicio_2026} contains atmospheric parameters for about 35 million stars. We initially used astrometric surface gravities $\logg_\mathrm{astrometric}<4\,$dex (\citetalias{Palicio_2026}, Section 3.2), to pre-select giant stars over dwarfs more robustly than using a selection in the GSP-Spec raw surface gravity values $\logg_{\mathrm{Spec}}$ (\texttt{ap\_rvs.logg\_gspspec}). This pre-selection resulted in 22,536,583 giant stars. We then follow the approach of \citetalias{Palicio_2026} to calibrate the raw GSP-Spec surface gravities using the same, roughly 290,000, benchmark stars that have asteroseismic data. The \citetalias{Palicio_2026} calibration, however, produces only a simple, parametric calibration to the \textit{Gaia} DR4 GSP-Spec gravities. In contrast, we now apply a more flexible calibration in this work by explicitly learning the surface gravity calibration $\Delta \logg$ as a function of $(T_{\mathrm{eff}}, \text{[Fe/H]}, L, \logg_{\mathrm{Spec}})$. This is performed using a conditional normalizing flow, a neural network-based smooth density estimator (e.g., \citealt{Hon_2024, Stone-Martinez_2025}). Here, the additional conditional inputs are \textit{Gaia} DR4-specific, where $T_{\mathrm{eff}}$ is the GSP-Spec effective temperature (\texttt{ap\_rvs.teff\_gspspec}), [Fe/H] is the iron abundance (\texttt{ap\_rvs.mh\_gspspec})\footnote{The metallicity parameter [M/H] tracks iron abundance, as described in \citet{RecioBlanco2023}.}, and $L$ is the \citetalias{Palicio_2026} bolometric luminosity computed following the method by \citet{de_Laverny_2026}. These variables allow the network to account for the systematic structure of the spectroscopic gravity errors while retaining the asteroseismic scale as the target. 

\begin{figure*}
\includegraphics[width=\textwidth]{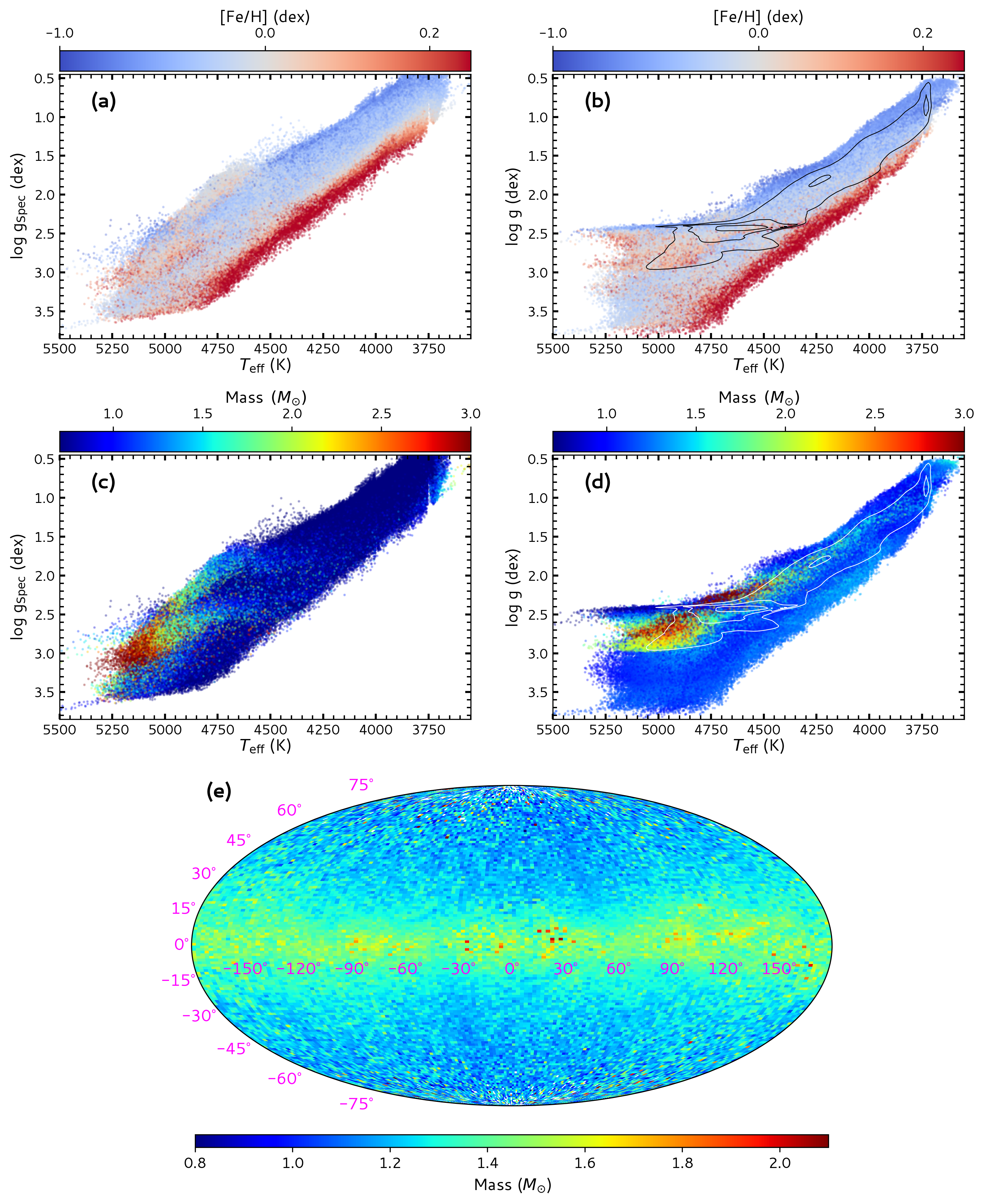}
 \caption{The sample of 526,781 DR4 stars after seismic and spectroscopic quality cuts. Panels (a) and (b) present the sample in Kiel diagrams color-coded by metallicity before (a) and after (b) the surface gravity calibration, with $\logg = \logg_{\mathrm{Spec}} +\Delta \logg$. The respective panels (c) and (d) are similar, but color-coded by mass. Contour lines are drawn in panels (b) and (d) to indicate highly populated regions in the diagrams. Panel (e) displays the spatial distribution of the sample in Galactic coordinates using a Mollweide projection.
}
 \label{fig:fullsample_calibration}
\end{figure*}

The \textit{Gaia} DR4 sample spans a substantially broader range of stellar properties than our training set, which raises the risk of unreliable predictions when the network encounters previously unseen combinations of input parameters. To mitigate this risk, we restrict our analysis to stars whose properties are well represented by the training distribution. To do so, we train a second normalizing flow that estimates the joint probability density of the training inputs, $p\,(T_{\mathrm{eff}}, \text{[Fe/H]}, L, \logg_{\mathrm{Spec}})$. We then evaluate the log probability density of each prediction under this flow as a measure of how well its combination of stellar parameters is represented in the training set. We define a log probability value of -2.61, the threshold above which 99\% of the training data sits, to determine if a star is sufficiently well represented by the coverage of training data (see Appendix \ref{appendix:training_sample}). We thus identify 4,070,010 \textit{Gaia} DR4 stars with log-probability $> -2.61$ to be calibrated by our method. The full catalog comprising these stars is presented in Appendix \ref{appendix:extended_catalog} , spanning approximately $3700< \teff/{\rm K}<6200$, $0.6< \logg \text{/dex}<3.9$ and $\mathrm{-1.0<[Fe/H]/dex}<0.6$ with a median $\logg$ uncertainty of 0.22 dex.

\subsection{Seismic-calibrated Kiel diagrams}



To further highlight evolutionary properties of the \textit{Gaia} DR4 catalog, we identify a high quality sample with the spectroscopic selection\footnote{\texttt{all\_source\_rvs.rvs\_spec\_sig\_to\_noise} $> 100$ \texttt{AND}\newline\texttt{ap\_rvs.logchisq\_gspspec} $< -3.7$ \texttt{AND}\newline$(\texttt{ap\_rvs.mh\_gspspec\_upper} - \texttt{ap\_rvs.mh\_gspspec\_lower})/2 < 0.025$}: S/N $>100$, $\log(\chi^2)<-3.7$ and $\sigma_\mathrm{[Fe/H]}<0.025\,$dex, which preserves 526,781 stars with a median $\logg$ uncertainty of 0.07 dex.

Figure~\ref{fig:fullsample_calibration}a shows the Kiel diagram of our benchmark sample using the uncalibrated GSP-Spec data, while Figure~\ref{fig:fullsample_calibration}b shows the sample after our surface gravity calibration. The effect of the seismic calibration is striking because it sharpens the locations of known astrophysical populations, particularly where stars accumulate in the Kiel diagram. These are primarily the helium-core burning stars (1) on the blue horizontal branch, (2) in the red clump and (3) the secondary clump ($\logg\approx2.4$-$2.9\,$dex \citep{Casagrande14SAGA,Pinsonneault18}),
though the contours also reveal the red giant branch bump near $\logg\approx2.6\,$dex \citep{Shetrone2019,RecioBlanco2023,Pinsonneault2025,Cao2026} and the asymptotic giant branch bump near $\logg\approx1.8\,$dex \citep{Dreau2022} (see also section~\ref{sec:tracing-ssp}).  

\subsection{Seismic-calibrated spectroscopic masses}

The seismic $\logg$ used in the calibration is based on the so-called \numax\ scaling relation, $\nu_\mathrm{max} \propto g/\sqrt{\teff}$, where \numax\ is the frequency of maximum acoustic power, $g$ is surface gravity and $\teff$ is effective temperature; all scaled to the Sun \citep{Brown91,KjeldsenBedding95}. 
After calibration, we can therefore use the relation by \citet[][Eq 2]{Stello07} to translate all the $\logg$ values into seismic-calibrated spectroscopic masses (through $g \propto M/R^2$ and the Stefan--Boltzmann relation) as: $M \propto gL/\teff^4$. 
The resulting mass range of the full catalog is $0.6\lesssim M/\mathrm{M}_\odot\lesssim 5.0$ with a typical (median) uncertainty of $\sim15\%$. A comparison of these masses with those estimated from asteroseismology in Appendix \ref{appendix:mass_seismic} shows that the mass scale of these spectroscopic masses agrees to within $\sim3\%$ of seismic benchmark samples.

We present the spectroscopic masses in the Kiel diagrams of Figure~\ref{fig:fullsample_calibration}c (using raw GSP-Spec $\logg$) and Figure~\ref{fig:fullsample_calibration}d (using the seismic-calibrated $\logg$). 
This further highlights the power of the $\logg$ calibration, resulting in features and mass distributions in the Kiel diagram that resemble expectations from stellar modeling. As an independent check, we present the correspondence of our derived masses in terms of Galactic populations in Figure~\ref{fig:fullsample_calibration}e. 
We indeed find the expected trend of higher mass (younger) stellar population concentrated into star-forming regions near the Galactic midplane and evidence of flaring in the outer disk (e.g., \citealt{Mackereth_2017}).


\section{Dissecting Stellar Populations Within the Kiel Diagram}
\label{sec:tracing-ssp}
\begin{figure*}
\includegraphics[width=\textwidth]{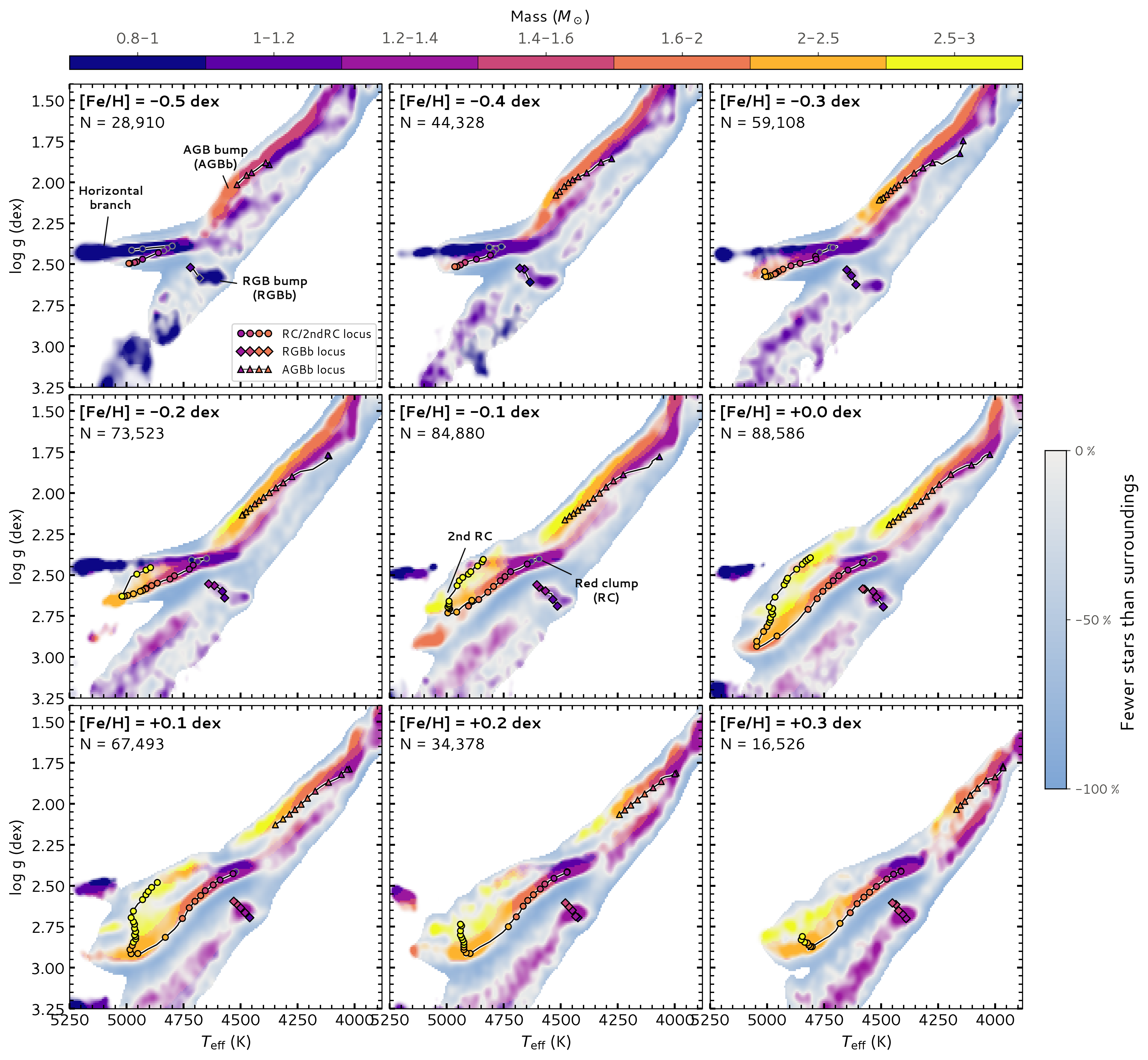}
 \caption{Heatmaps indicating where the sample of 526,781 DR4 stars accumulate in the Kiel diagram as a function of mass and metallicity ($\pm0.05$ dex). Solid, opaque colors indicate regions with a high star count. In each panel, the location of stars in a significant evolutionary phase (RC/2ndRC, RGBB, AGBB) at their most populated are marked by points, with the locations forming trajectories when traced over mass.}
 \label{fig:overdensity_loci}
\end{figure*}

To examine the effect of metallicity on stellar populations in the calibrated Kiel diagram, we observe stellar overdensities in nine non-overlapping metallicity intervals from $-0.5$ to $+0.3\,$dex in Fig. \ref{fig:overdensity_loci}. To identify local overdensities, we constructed a 2D histogram of the stellar distribution and computed its ratio smoothed by a narrow filter (Gaussian width 17 K $\times$ 0.03 dex) and with a broader filter (75 K $\times$ 0.13 dex). When these local overdensities are color-coded by median mass as in Figure \ref{fig:overdensity_loci}, they reveal the general trend that stars shift cooler for increasing metallicity, as well as subtle changes in the morphology of the stellar sub-populations:

\begin{enumerate}
    \item The change from low metallicity helium-core burning stars akin of low-mass``horizontal branch" stars (top-left) to the more common near-solar metallicity (and mass) stars often denoted the red clump.
    \item Near and above solar metallicity, the so-called secondary clump stars at higher $\logg$ and $\teff$. These are more massive stars that ignited their helium burning in partial or fully non-degenerate cores \citep{Girardi1999}.
    \item The presence of a feature consistent with the asymptotic giant branch (AGB) bump at around $\logg=1.8\,$dex \citep{Dreau2022}. This evolutionary point signifies the end of the helium core burning phase and the start of the helium-shell burning AGB phase. 
    \item The emergence of a bi-modality in the red giant branch (including its bump) in the form of a parallel branch at metallicities lower than $-0.3\,$dex. This was already hinted at in \textit{Gaia} DR3 data by \citet{RecioBlanco2024} who showed that these stars have chemistry and kinematics in agreement with thick disk stars. The analysis of these stars is the subject of a forthcoming paper.
\end{enumerate}

\begin{table}
\centering
\caption{Measured positions of the red clump (RC), RGB bump (RGBB) and AGB bump (AGBB). The full version of this table is available in a machine-readable format in the online journal, with a portion shown here for guidance regarding its form and content.}
\label{tab:loci_preview}
\begin{tabular}{lcccc}
\toprule
Feature & {[Fe/H]} & Mass ($M_\odot$) & $T_{\rm eff}$ (K) & $\log g$ (dex) \\
\midrule
\multirow{9}{*}{RC/2ndRC}
 & $-0.7$ & 0.76 & 5039 & 2.421 \\
 &        & 0.78 & 4997 & 2.414 \\
 &        & $\cdots$ & $\cdots$ & $\cdots$ \\
 &        & 1.26 & 4981 & 2.452 \\
 & $\vdots$ & $\vdots$ & $\vdots$ & $\vdots$ \\
 & $+0.4$ & 1.06 & 4345 & 2.365 \\
 &        & 1.08 & 4349 & 2.371 \\
 &        & $\cdots$ & $\cdots$ & $\cdots$ \\
 &        & 1.88 & 4565 & 2.590 \\
\midrule
\multirow{9}{*}{RGBB}
 & $-0.5$ & 0.94 & 4680 & 2.585 \\
 &        & 1.02 & 4705 & 2.535 \\
 &        & $\cdots$ & $\cdots$ & $\cdots$ \\
 &        & 1.06 & 4720 & 2.520 \\
 & $\vdots$ & $\vdots$ & $\vdots$ & $\vdots$ \\
 & $+0.4$ & 1.30 & 4370 & 2.700 \\
 &        & 1.32 & 4370 & 2.690 \\
 &        & $\cdots$ & $\cdots$ & $\cdots$ \\
 &        & 1.46 & 4385 & 2.635 \\
\midrule
\multirow{9}{*}{AGBB}
 & $-0.6$ & 1.06 & 4400 & 1.871 \\
 &        & 1.10 & 4430 & 1.915 \\
 &        & $\cdots$ & $\cdots$ & $\cdots$ \\
 &        & 1.20 & 4495 & 1.965 \\
 & $\vdots$ & $\vdots$ & $\vdots$ & $\vdots$ \\
 & $+0.3$ & 1.26 & 3965 & 1.771 \\
 &        & 1.28 & 3964 & 1.775 \\
 &        & $\cdots$ & $\cdots$ & $\cdots$ \\
 &        & 2.00 & 4169 & 2.035 \\
\bottomrule
\end{tabular}
\end{table}

\subsection{Evolutionary Points Within the Kiel Diagram} \label{section:ev_points}

\begin{figure*}
\includegraphics[width=\textwidth]{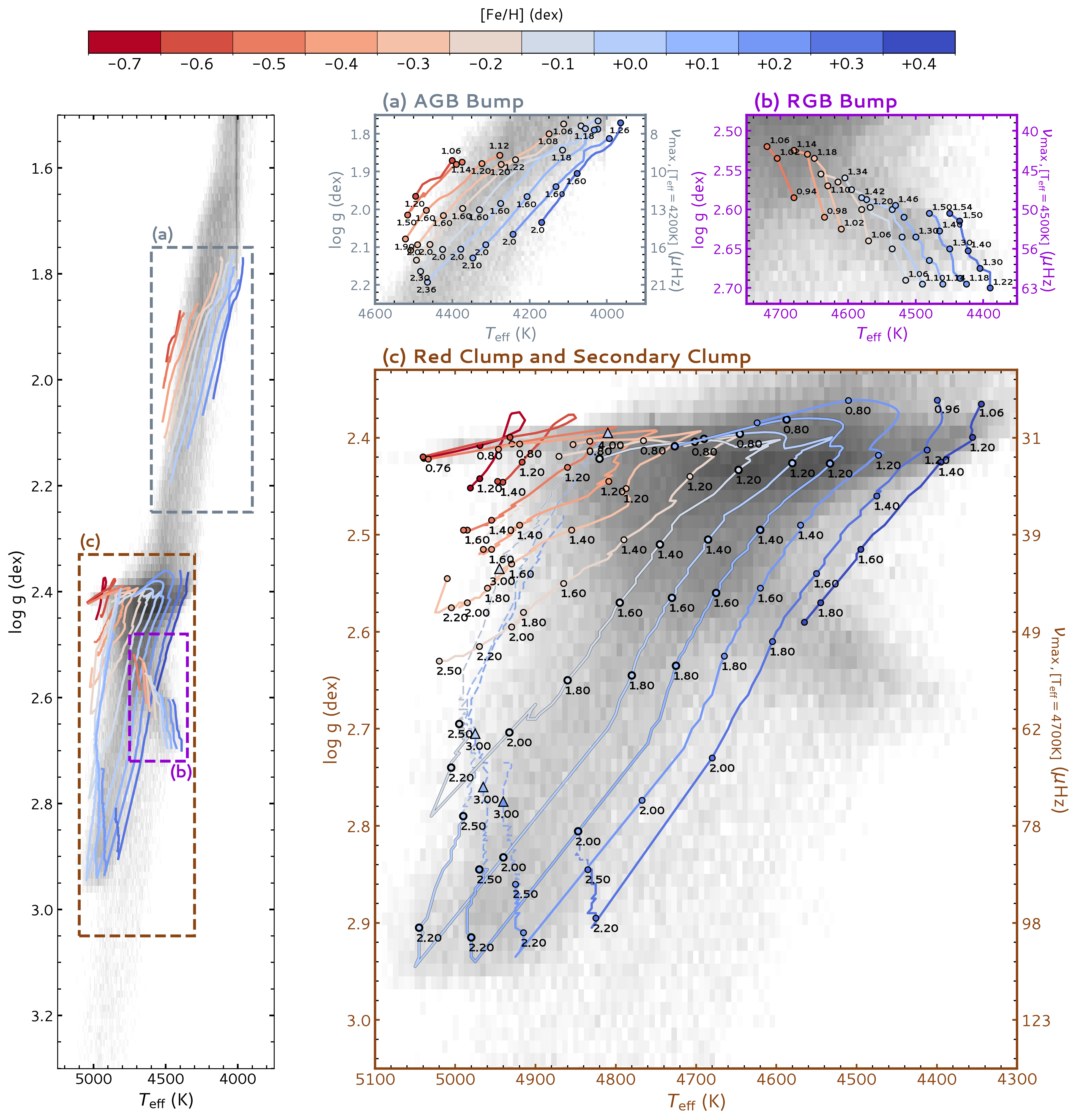}
 \caption{Locations of evolutionary states measured in this study as a function of mass and metallicity, presented over the Kiel diagram. The right panels show zoomed-in views of the (a) asymptotic giant branch (AGB) bump, the (b) red giant branch (RGB) bump, and the (c) red clump combined with the secondary clump regions. Dashed lines in (c) represent the trajectories of 3-4 $M_{\odot}$ stars, which trace a loop upwards in the diagram to lower surface gravities. In panels (a-c), indicative values of the oscillation frequency at maximum power, $\nu_{\mathrm{max}}$, are displayed on the alternate axes.}
 \label{fig:Kiel_loci}
\end{figure*}

The distribution of stars within each panel of Figure \ref{fig:overdensity_loci} are not canonically simple stellar populations because they represent a range of masses, ages, and [$\alpha$/Fe] abundances. However, each slice allows identifying specific locations at which stars of a given mass accumulate, which serves as a powerful tracer of stellar evolution that may be used to calibrate stellar models. Within $\pm0.05$ dex windows in [Fe/H] $\in[-0.7, 0.4]$, we further slice the downselected sample in increments of 0.02$M_{\odot}$ and identify the coordinates corresponding to the resulting stellar overdensities. As described in Appendix \ref{appendix:evolutionary_points}, this was performed training a normalizing flow to model $p(T_{\mathrm{eff}}, \log g, L |~\text{[Fe/H]})$ over the seismically calibrated Kiel diagram, followed by visual inspection over the predicted overdensities. The results of the evolutionary point identification for the helium-core burning red clump and secondary clump, the asymptotic giant branch bump, and the red giant branch bump are presented in Fig. \ref{fig:Kiel_loci} and tabulated in Table \ref{tab:loci_preview}.

\begin{figure*}
\includegraphics[width=\textwidth]{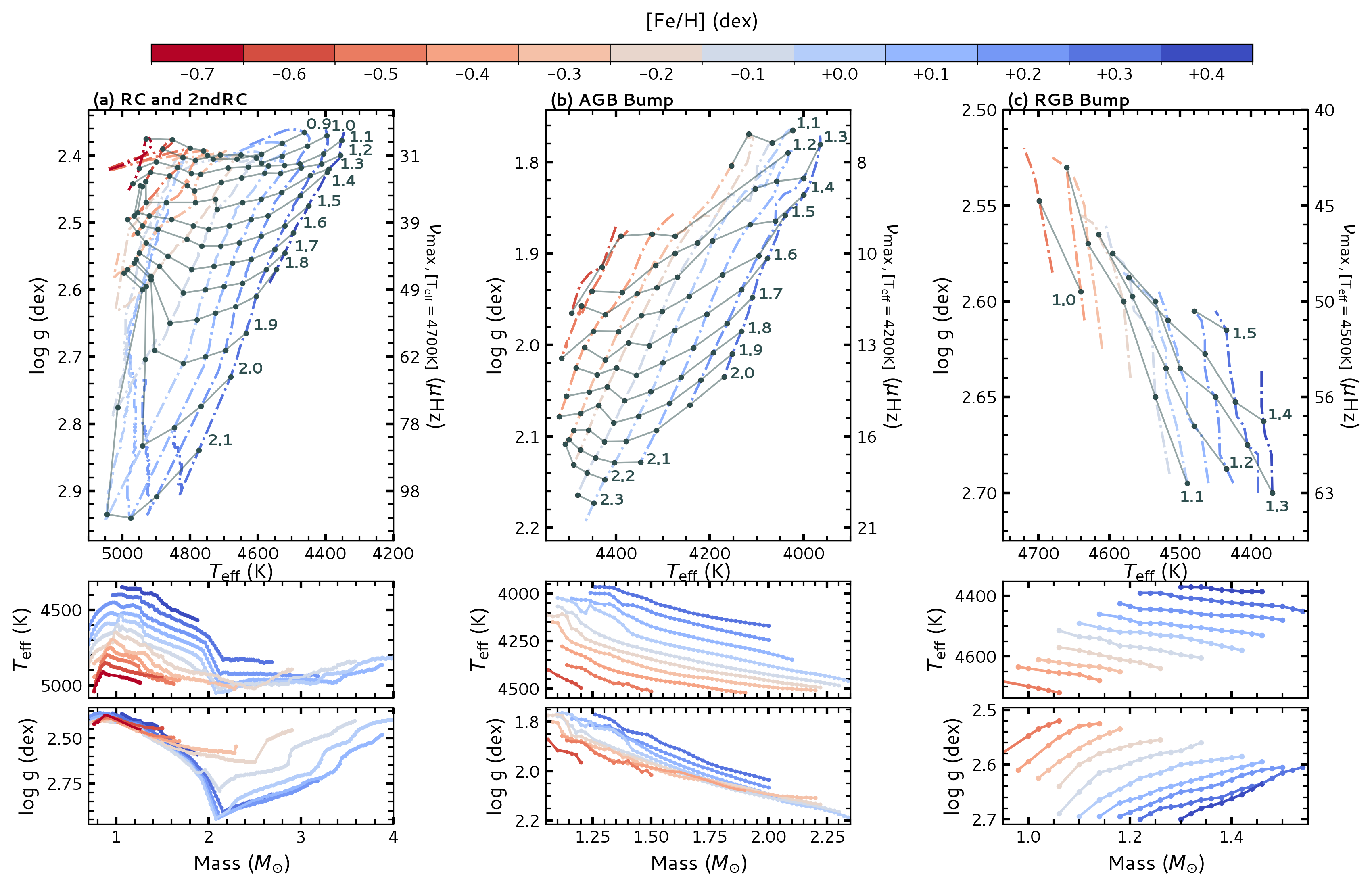}
 \caption{The locations in Figure \ref{fig:Kiel_loci} presented as a function of mass. In the top row, solid lines connect points within trajectories with the same mass. The bottom row presents the variation of effective temperature ($T_{\mathrm{eff}}$) and surface gravity $\log g$ directly as a function of mass.
}
 \label{fig:mass_loci}
\end{figure*}

We present the following:

\begin{itemize}
    \item An empirical asymptotic giant branch bump location as a function of mass and metallicity. The AGB bump occurs because the establishment of the helium-burning shell creates a temporary reversal in stellar size, luminosity, and $\logg$, resulting in a pile-up of stars analagous to the RGB bump, though for different astrophysical reasons \citep{Castellani1991,ChristensenDalsgaard2015}.
    \item The red giant branch bump is presented at typical oscillation frequencies at $\nu_{\mathrm{max}}\sim50\mu$Hz. This is in broad agreement with \citet{Khan2018}, but spanning a wider range of mass and metallicity.
    \item A detailed look at how the stars of a given metallicity move along helium core burning phase (red clump and secondary clump). Metal-poor tracks (particularly [Fe/H] $\in$ [-0.4, 0] dex) in Figure~\ref{fig:Kiel_loci}c show a sharp cool dip around $\logg=2.41\,$dex, equivalent to the range $M=1.1$-$1.2\mathrm{M}_\odot$.
    This is a result of the red clump location transitioning from being dominated by $\alpha$-rich stars to $\alpha$-poor stars.
    \item A complementary view of evolutionary trajectories as a function of mass in Fig. \ref{fig:mass_loci}. These may highlight other useful stellar model calibration features, including the minimum mass at which stars ignite helium burning in a fully non-degenerate core (the mass that reaches maximum $\logg$ for each metallicity) \citep{Girardi1999}. 
\end{itemize}

\section{Discussion and Limitations}

\textit{The interpretation of stellar masses.} The calibrated \textit{Gaia} DR4 $\logg$ values reveal rich, small-scale structure. While this calibrated sample is far larger than present asteroseismic catalogues, their masses must be interpreted differently from asteroseismic masses. Because they are computed from $\logg$, $L$, and $T_{\mathrm{eff}}$, they are therefore strictly a measure of location on the Kiel diagram and are not independent mass measurements. 

\textit{The role of machine learning.} The role of the surface gravity calibration learned from machine learning is to determine a single correction factor to each combination of $T_{\mathrm{eff}}$, $L$ and [Fe/H], and so real star-to-star differences in measurements can be suppressed. In tracking the positions of evolutionary features tracked in Section \ref{section:ev_points}, the smoothness of the trajectories is a feature of the normalizing flow, which is a smooth density estimator. 
In a similar fashion, this suppresses real star-to-star differences in the interest of obtaining a smooth interpolation of stellar mass within a metallicity bin. 

\textit{Agnosticism to [$\alpha$/Fe].} 
Our estimation of stellar masses in this work is limited to the low-$\alpha$ population of red giants probed by Gaia DR4. The effect of incorporating a range of [$\alpha$/Fe] values would be to shift locations corresponding to specific mass coordinates within the Kiel diagram. In our current construction of evolutionary sequences, we assume the negligible contribution of [$\alpha$/Fe], given that the location of a cooler, high-$\alpha$ population can easily be disentangled by visual inspection. The case of the metal-poor clump indeed represents the extreme scenario of this contamination, and we do not expect the coordinates to be strongly perturbed by $\alpha$-rich stars, which will be studied in forthcoming work.

\newpage

\begin{acknowledgements}
D.S. is supported by the Australian Research Council (DP250104267). A.R.B acknowledges support from the Hunstead Distinguished Visitor program of the Sydney Institute for Astronomy (University of Sydney). This work has made use of data from the European Space Agency (ESA) mission {\it Gaia} (\url{https://www.cosmos.esa.int/gaia}), processed by the {\it Gaia} Data Processing and Analysis Consortium (DPAC, \url{https://www.cosmos.esa.int/web/gaia/dpac/consortium}). Funding for the DPAC
has been provided by national institutions, in particular the institutions participating in the {\it Gaia} Multilateral Agreement.
\end{acknowledgements}



\appendix

\section{Training Sample} \label{appendix:training_sample}

\begin{figure}
\includegraphics[width=0.5\textwidth]{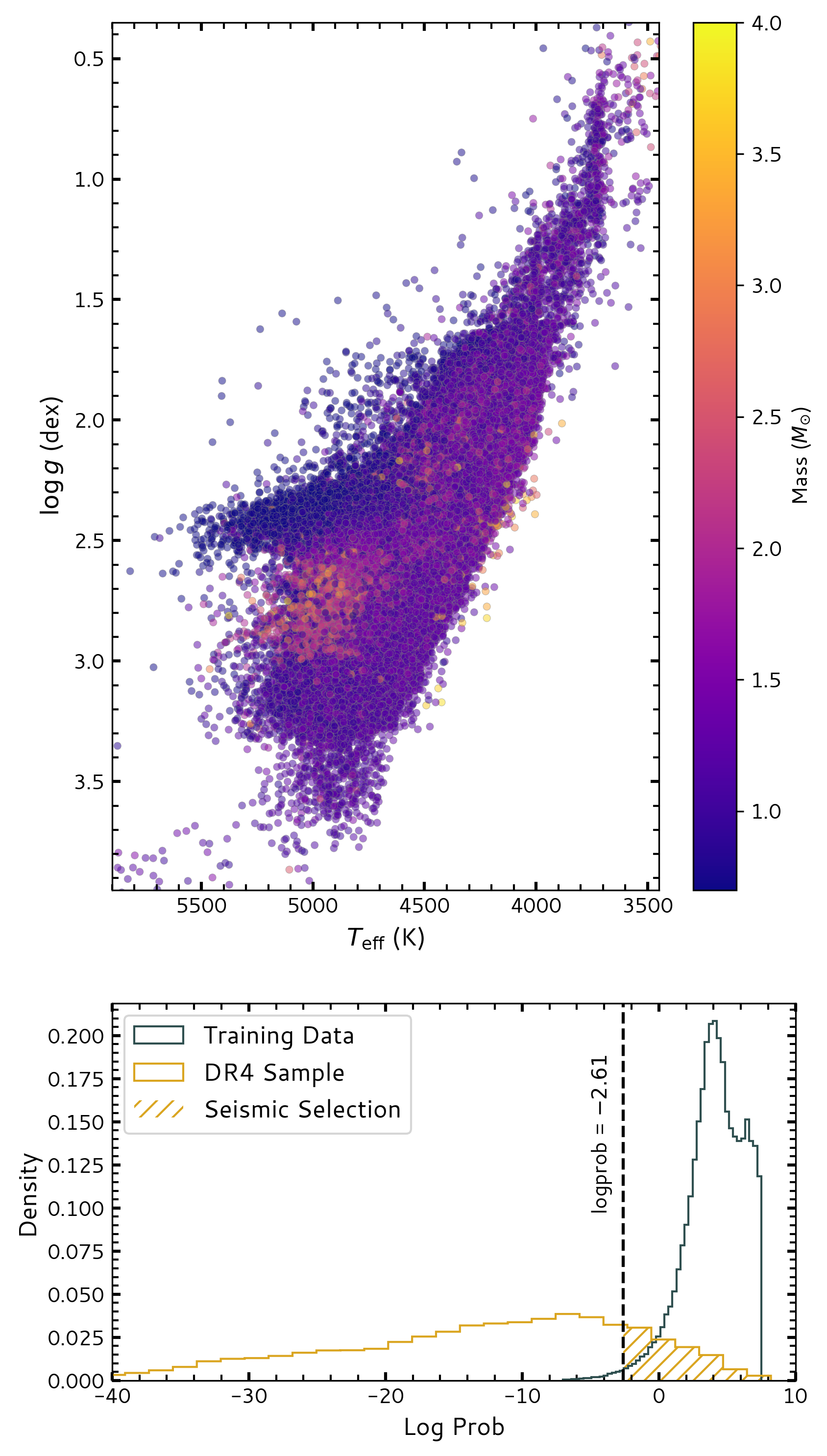}
 \caption{(Top) Kiel diagram of all red giants in the training set. (Bottom) The distribution of log probabilities of training data and the DR4 sample under the second normalizing flow, along with the cut at -2.61 corresponding to the 1st percentile of the training data.}
 \label{fig:training}
\end{figure}

Fig. \ref{fig:training} shows the distribution of 288,198 training stars from \citetalias{Palicio_2026} that were used to determine the $\logg$ calibration and the asteroseismic quality cut in this work. The top panel shows the Kiel diagram, whereby the y-axis is the asteroseismic $\logg$, computed with each star's measured $\nu_{\mathrm{max}}$ and the \textit{Gaia} $\teff$. The lower panel presents the log probability of training and \textit{Gaia} DR4 data under the second normalizing flow in this study. 

\section{Catalog of Surface Gravity-Calibrated \textit{Gaia} DR4 Red Giants}\label{appendix:extended_catalog}

Table \ref{tab:catalogue} presents the extended catalog of 4,070,010 \textit{Gaia} DR4 red giants for which we calibrate with the normalizing flow in this study, selected to have
log-probabilities $>-2.61$ to indicate a high level of representation from the training data.

\begin{table*}
\centering
\caption{The extended catalog of 4,070,010 \textit{Gaia} DR4 stars. The binary flag \texttt{spec\_flag} indicates whether a star belongs to the benchmark sample of 526,781 stars that passed additional spectroscopic quality checks. The full version of this table is available in a machine-readable format in the online journal, with a portion shown here for guidance regarding its form and content.}
\label{tab:catalogue}
\begin{tabular}{lrrrrrrrr}
\toprule
\textit{Gaia} DR4 source ID
& $\log g$
& $\sigma_{\log g}$
& $T_{\mathrm{eff}}$
& $[\mathrm{Fe/H}]$
& \texttt{spec\_flag}
& $M$
& $\sigma_M$ & logprob \\
& (dex)
& (dex)
& (K)
& (dex)
&
& ($M_\odot$)
& ($M_\odot$) \\
\midrule
6309267169247075072 & 2.616 & 0.056 & 4502 & -0.132 & 1 & 1.102 & 0.144 &  4.205 \\
2895939183170302720 & 2.569 & 0.069 & 4344 &  0.203 & 1 & 1.227 & 0.198 &  0.645 \\
5276475801129860352 & 0.725 & 0.097 & 3792 & -0.665 & 0 & 1.023 & 0.235 & -2.353 \\
3351792993195328128 & 0.772 & 0.067 & 3796 & -0.629 & 1 & 0.952 & 0.150 & -1.518 \\
5681242280834480256 & 1.576 & 0.078 & 4068 & -0.297 & 1 & 1.306 & 0.237 &  0.855 \\
5419469109389193472 & 3.313 & 0.087 & 5073 &  0.098 & 1 & 1.050 & 0.211 & -1.725 \\
4217756226541828352 & 2.350 & 0.084 & 4486 & -0.130 & 0 & 1.110 & 0.217 &  3.472 \\
2129532853666622336 & 2.441 & 0.064 & 4559 &  0.139 & 1 & 1.172 & 0.181 &  6.685 \\
2667183658708673024 & 2.406 & 0.060 & 4621 & -0.164 & 1 & 1.060 & 0.148 &  6.107 \\
6233889123113442688 & 2.416 & 0.085 & 4509 &  0.021 & 0 & 1.207 & 0.238 &  5.760 \\
\bottomrule
\end{tabular}
\end{table*}

\section{Mass Comparison With Seismic Benchmarks} \label{appendix:mass_seismic}

\begin{figure}
\includegraphics[width=0.5\textwidth]{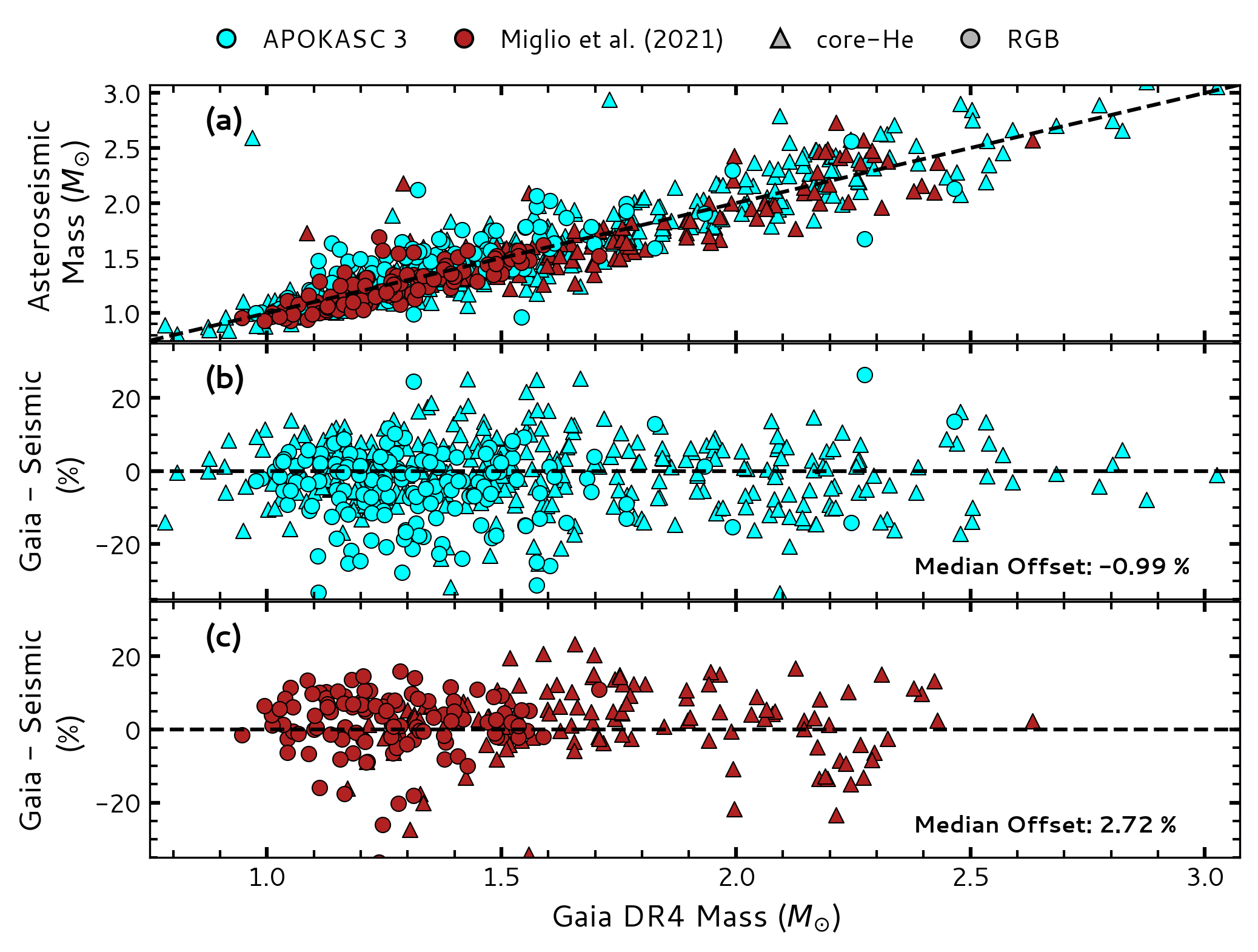}
 \caption{Gaia DR4 GPS-Spec spectroscopic mass (based on the seismic-calibrated $\logg$ from this work) versus seismic benchmark masses from APOKASC-3 \citep{Pinsonneault2025} and \citet{Miglio2021}.
}
 \label{fig:mass-comparison}
\end{figure}

To compare our masses with previous seismic masses, we cross-matched our sample with \citet{Miglio2021} and APOKASC-3 \citep{Pinsonneault2025}. Our masses are $\sim$1\% smaller than the APOKASC-3 values (Fig. \ref{fig:mass-comparison}b) and $\sim2.7$\% larger than those from \citet{Miglio2021} (Fig. \ref{fig:mass-comparison}c).  
For the overlap sample across all three sources, our mass scale sits nearly in the middle ($+2.4$\% to \citet{Miglio2021} and $-2.8$\% to APOKASC-3). 
The scatter in the mass differences are 8-9\% relative to those two seismic sources, which is dominated by our (larger) mass uncertainty.  Given the uncertainties quoted in \citet{Miglio2021} and APOKASC-3, we estimate the true uncertainty of our masses to be 6-8\% (for this seismic overlap sample).

\section{Identifying Evolutionary Points} \label{appendix:evolutionary_points}

To identify evolutionary points, we modelled $p(T_{\mathrm{eff}}, \logg~| M, \text{[Fe/H]})$ over all plausible combinations of mass and metallicity by training a normalizing flow to first learn $p(T_{\mathrm{eff}}, \log g, L |~\text{[Fe/H]})$, followed by applying the conditional dependence in mass via $M \propto gL/\teff^4$.

\begin{figure}
\includegraphics[width=\textwidth]{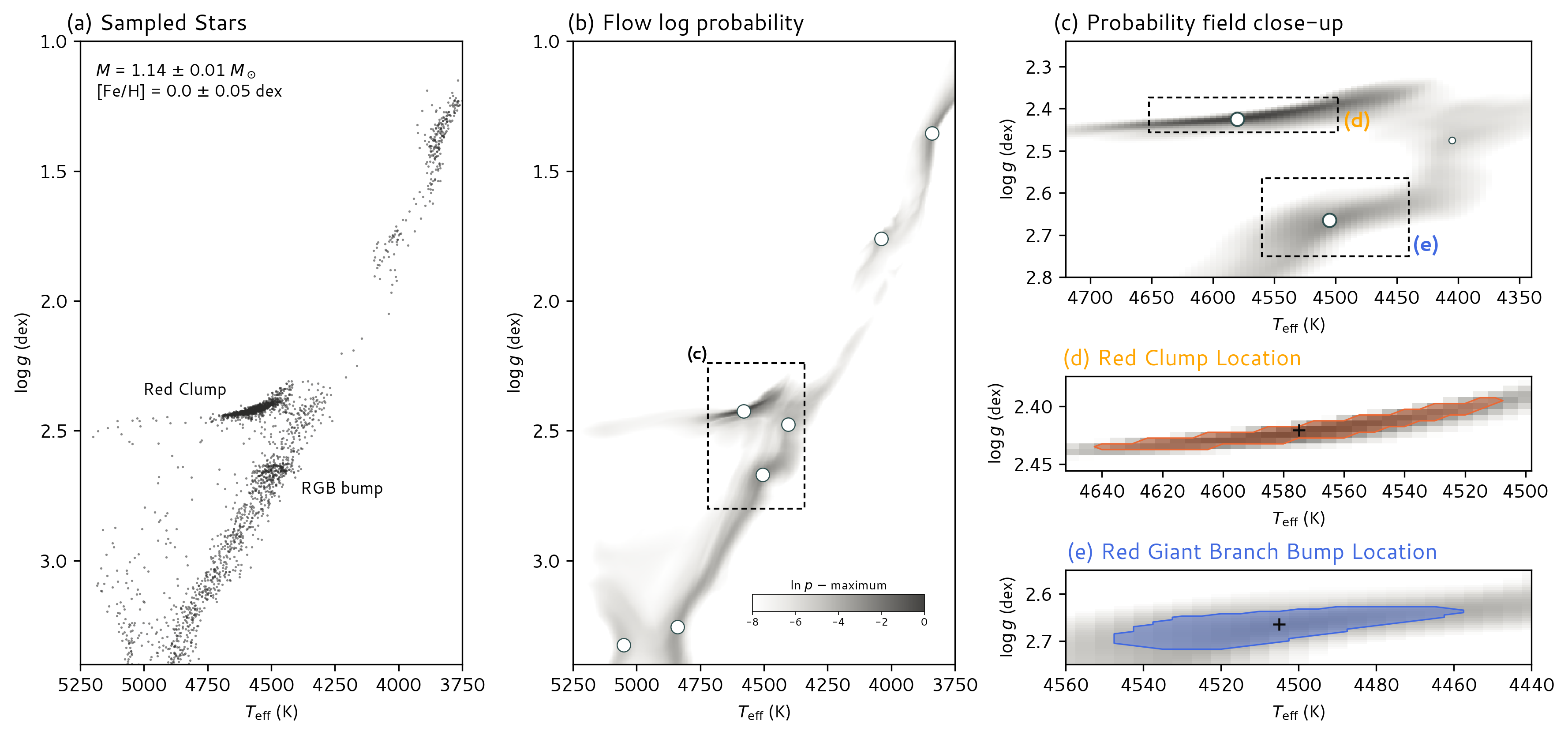}
 \caption{A description of evolutionary point identification in this work. (a) Selection of a sample of 2,638 stars within a 0.01$M_{\odot}$ and $\pm0.05$ dex window. (b) Estimate of $p(T_{\mathrm{eff}}, \logg~| M, \text{[Fe/H]})$ from the normalizing flow, which emulates the stellar density in (a). (c) Close-up of the region corresponding to the red clump and the red giant branch bump from the probability field. (d-e) Location of evolutionary points as the peak of a smoothed region containing at least half of the peak's density.}
 \label{fig:field-coordinates}
\end{figure}

Under this conditional distribution, evolutionary features such as the red clump and the RGB bump appear as regions of high log probability for a given mass-metallicity combination, as presented in the correspondence in Figs. \ref{fig:field-coordinates} a-b. Given a smooth map of where stars are concentrated on the Kiel diagram, we identify each feature as the peak closest to where it is expected (Fig. \ref{fig:field-coordinates}c). The location of the RC is identified as the centroid of the densest 50\% of its peak (Fig. \ref{fig:field-coordinates}d), while that for the RGB bump and AGB bump is recorded as the peak itself. Given the extended nature of the secondary red clump, we report the highest surface gravity at which the log probability remains above a 50\% of the maximum. We adopt this criterion as a trace of the maximum reach of the structure.

\bibliographystyle{aasjournalv7}
\bibliography{references}


\end{document}